\documentclass[%
 reprint,
superscriptaddress,
preprintnumbers,
 amsmath,amssymb,
 aps,
]{revtex4-2}

\usepackage{dcolumn}%
\usepackage{bm}%
\usepackage{amsmath}
\usepackage{amssymb}
\usepackage{amsfonts}
\usepackage{amsthm}
\usepackage{amsbsy}
\usepackage{array}
\usepackage{mathtools}
\usepackage[usenames,dvipsnames]{xcolor}
\usepackage{subcaption}
\usepackage{dsdshorthand}
\usepackage{graphicx}
\usepackage[vcentermath]{youngtab}
\usepackage{slashed}
\usepackage{soul}
\usepackage{tikz}
\usetikzlibrary{decorations.pathmorphing}
\usetikzlibrary{positioning,decorations.pathreplacing}
\usetikzlibrary{calc}
\tikzset{snake it/.style={decorate, decoration=snake}}
\usepackage{tikz-feynman}

\newcommand{\Li}{\text{Li}}
\providecommand{\nn}{\nonumber}

\newcommand{\BFKL}{\textrm{BFKL}}

\newcommand{\QQCconj}{\widetilde{\mathrm{QQC}}}
\newcommand{\QQC}{\mathrm{QQC}}
\newcommand{\abar}{\bar{\alpha}_s}
\newcommand{\head}[1]{\emph{#1.}---}

\usepackage{hyperref}%

\begin{document}

\preprint{MIT-CTP 6184, CERN-TH-2026-349}

\title{
Taming Charge-Charge Correlation in the Bulk with Celestial Harmonic Analysis
}%

\author{Hao Chen}
\email{hao\_chen@mit.edu}
\affiliation{Center for Theoretical Physics - a Leinweber Institute, Massachusetts Institute of Technology, Cambridge, MA 02139, USA}
\author{Pier Francesco Monni}
\email{pier.monni@cern.ch}
\affiliation{CERN, Theoretical Physics Department, CH-1211 Geneva 23, Switzerland}
\author{Gherardo Vita}
\email{gherardo.vita@cern.ch}
\affiliation{CERN, Theoretical Physics Department, CH-1211 Geneva 23, Switzerland}
\author{Hua Xing Zhu}
\email{zhuhx@pku.edu.cn}
\affiliation{School of Physics, Peking University, Beijing 100871, China}
\affiliation{Center for High Energy Physics, Peking University, Beijing 100871, China}

\begin{abstract}
Correlation functions of conserved currents, such as energy and electric charge, encode fundamental properties of the dynamics of field theories. 
While energy correlators have been widely studied in the literature,
the understanding of charge correlators in Quantum Chromodynamics (QCD) is limited due to intricate infrared divergences in their perturbative series.
In this Letter, we identify the origin of infrared unsafety from symmetry and operator perspectives, and explain it as operator mixing between the product of two charge detectors and the BFKL detector, which measures the density of color dipoles on the celestial sphere. Through celestial harmonic analysis and detector matching, we renormalize the charge-charge correlator and propose a factorization formula that separates perturbative and non-perturbative contributions in the bulk. 
The non-perturbative function probes the charge correlation of the QCD vacuum in the presence of a light-like Wilson-line defect, and its anomalous scaling is governed by celestial BFKL dynamics. We test the predicted evolution against a Monte Carlo simulation of the full non-linear large-$N_c$ dipole cascade.
\end{abstract}

\maketitle

\head{Introduction}
A fundamental challenge in understanding the strong nuclear force is bridging the gap between the fundamental degrees of freedom, namely quarks and gluons as they appear in the Lagrangian of Quantum Chromodynamics~(QCD), and the observed degrees of freedom, which are hadrons such as protons and pions. In high energy collisions, like those at the Large Hadron Collider, quarks and gluons are produced abundantly on timescales as short as $10^{-26}$ seconds. 
What follows is a parton shower, during which an increasing number of quarks and gluons are created, eventually transitioning into observable hadrons around $10^{-23}$ seconds after the initial interaction. The dynamical confinement transition from quarks and gluons to hadrons, also known as \emph{hadronization}, remains one of the most mysterious aspects of QCD.

One way to probe hadronization dynamics is to measure the correlation between asymptotic energy and charge flow operators~\cite{Hofman:2008ar}, which bridge short-distance dynamics to macroscopic detector signals. A widely studied example is given by correlations of energy flow operators, which measure the energy deposited at a given angle ${n}^\mu$ on the celestial sphere. 
An observable of this type is the two-point energy correlator~(EEC)~\cite{Basham:1978bw,Basham:1978zq} which, in the limit in which the angle between two energy detectors is small, was shown to resolve the scales at which the transition from partons to hadrons occurs~\cite{Komiske:2022enw,CMS:2024mlf,ALICE:2024dfl,Lee:2024esz,Chen:2024nyc,Moult:2025nhu}.
An interesting question is whether correlations of other conserved quantities in quantum field theory, such as electric charge, can provide additional insight into hadronization dynamics (cf.~also~\cite{Lee:2023npz,Riembau:2024tom,Monni:2025zyv} 
for previous studies).

The charge detector $\mathcal{Q}(\vec{n})$ measures the total electric charge flowing in the direction $\vec{n}$, defined as the integral over detector time of the electromagnetic current operator $J_\mu$
\begin{align}\label{eq:charge-detector-def}
\mathcal{Q}(\vec{n}) = \lim_{r\to\infty} r^2 \int_{-\infty}^{\infty} dt \, n^i J_i(t, r\vec{n}).
\end{align}
In the following discussion, we distinguish the experimental measurable hadronic charge detector $\cQ_H$ and the partonic charge detector $\cQ_P$ in perturbative QCD (pQCD), which differ by the constituent degrees of freedom in the current operator in~\eqref{eq:charge-detector-def}.

While the matrix elements of one-point charge flow inside local sources are considered to be infrared (IR) safe~\cite{Riembau:2024tom}, this property breaks down starting from the two-point case -- the charge-charge correlator (QQC)
\begin{align}\label{eq:qqc-def}
&\mathrm{QQC}(z) =\langle \cQ(n_1) \cQ(n_2)\rangle\nn\\
&= \frac{-g^{\mu\nu}}{\sigma_{\rm tot}} \int d^4 x \, e^{iqx} \,
\langle 0| J_\mu(x) \, \mathcal{Q}(n_1) \mathcal{Q}(n_2) \, J_\nu(0) |0\rangle,
\end{align}
where $\sigma_{\text{tot}}$ is the total cross section, $Q=\sqrt{q^2}$ is the center-of-mass energy, and $z=\frac{(n_1\cdot n_2)q^2}{2(n_1\cdot q)(n_2 \cdot q)} = \frac{1-\cos \chi}{2}$, with $\chi$ being the angle between two detectors in the center-of-mass frame.
In this frame, $n^\mu_i=(1,\vec{n}_i)$ and $\QQC(z)$ is the charge-weighted pair density per unit solid angle of each detector, i.e.\ the measured distribution summed over ordered pairs of particles $i\neq j$ is
$\frac{1}{\sigma_{\rm tot}}\frac{d\sigma}{dz} = 16\pi^2\, \QQC(z)$.
The question of infrared safety of QQC was explored in~\cite{Lee:1981mf}, where it was found that it exhibits infrared divergences in pQCD starting at second order in the strong coupling $\alpha_s$~\cite{Lee:1981mf,Chicherin:2020azt,Korchemsky:2021okt}.
Recently, Ref.~\cite{Monni:2025zyv} showed that QQC becomes IR safe in the back-to-back limit $(z\to 1)$, a property dubbed leading-power safety, later generalized to back-to-back deep-inelastic scattering~\cite{Cao:2026fzq}.
In the bulk of the distribution ($0<z<1$), however, the IR unsafety of the QQC places it among the observables with the highest sensitivity to hadronization dynamics, in that it probes the flow of the electric charge when soft partons hadronize.

In dimensional regularization ($d = 4 - 2 \epsilon$), the divergent contribution in $e^+e^-$ collisions, at the lowest order in pQCD reads~\cite{Chen:QQCNLO,supplemental}
\begin{align}\label{eq:qqcdiv}
\mathrm{QQC}_P(z)= \left(\frac{\alpha_s}{4\pi}\right)^2 \frac{C_F\, \mathcal{Q}_2}{16\pi^2\,\epsilon}\, F(z) + \mathcal{O}(\epsilon^0, \alpha_s^3)\,,
\end{align}
for $0<z<1$. Here $\alpha_s$ the $\overline{\rm MS}$ coupling, $\mathcal{Q}_2=\sum_{f} e_f^2$ the sum of the squared charges of the active quarks, and
\begin{align}\label{eq:Fz}
F(z) &= \frac{1}{z^2}\bigg[2-\ln z+\frac{1-3z}{2\sqrt{z}}\\
&\times\Big(\ln\frac{1+\sqrt{z}}{1-\sqrt{z}}\,\ln z-4\,\Li_2(\sqrt{z})+\Li_2(z)\Big)\bigg]\,.\nn
\end{align}
The function $F(z)$ is positive, behaves as $F(z)\simeq \frac{2}{9z}(26-12\ln z)$ for $z\to 0$, and approaches $(4+\pi^2)/2$ for $z\to 1$, i.e.\ it is one power less singular than the leading-power back-to-back distribution~\cite{Monni:2025zyv}.
The physical mechanism underlying this divergence is that the $q\bar{q}$ correlated pair in~\eqref{eq:qqcdiv} comes from the splitting of a very soft gluon, which can occur at any point on the celestial sphere.

Therefore, this divergence is non-local in angle, and thus it cannot be removed via fragmentation functions~\cite{Field:1977fa,Collins:1981uw}, used for collinear unsafe observables.

In this Letter we present a novel way to understand and systematically describe the infrared divergence in \eqref{eq:qqcdiv}. We do this by developing a framework to separate IR and ultraviolet (UV) physics, which is sufficiently general to be applied also to correlations of other conserved charges, such as flavor or baryon number.
Our treatment combines physical understanding from non-global color evolution~\cite{Dasgupta:2001sh,Banfi:2002hw,Weigert:2003mm}, developed for precision phenomenology in collider physics, with the formalism of detector operator matching~\cite{Chang:2025zib} and celestial harmonic analysis~\cite{Dobrev:1977qv,Fitzpatrick:2011dm,Karateev:2018oml,Kologlu:2019mfz}. As a result, we turn QQC into a predictable observable and define a way to study hadronization through charge flow.\\

\begin{figure}[t]
    \centering
    \includegraphics[width=0.6\linewidth]{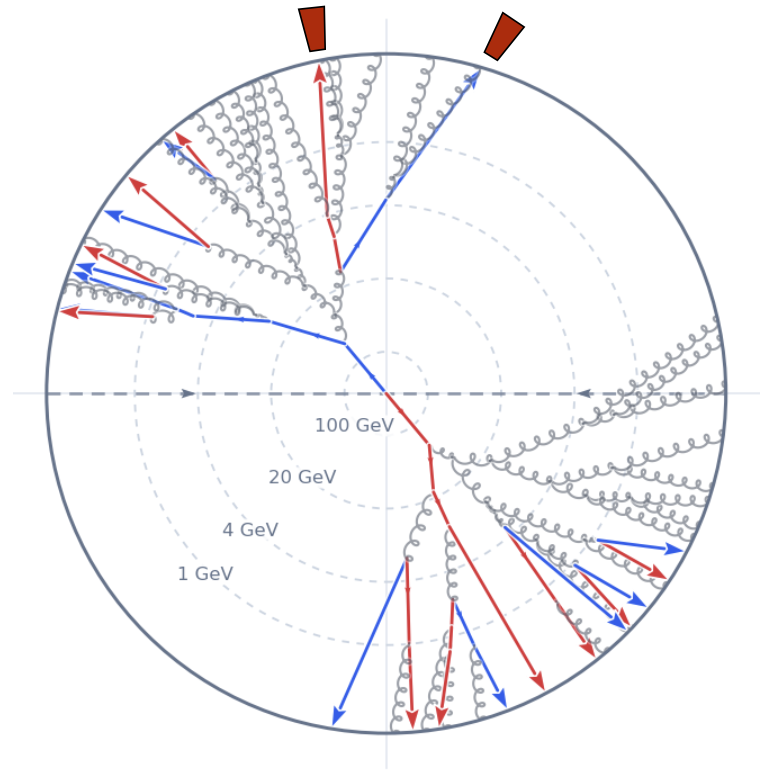}
    \caption{Illustrative 2D projection of evolution of QCD parton shower on the celestial sphere as a function of their energy scale from \textsc{Pythia}~\cite{Bierlich:2022pfr}. Charge detectors are denoted as solid red isosceles trapezoid. The IR divergent configuration comes from the splitting of a gluon into $q\bar {q}$ pair, as illustrated in the figure. }
    \label{fig:evolution}
\end{figure}

\begin{figure}[t]
    \centering
    \subfloat[\label{fig:feynman}]{
        \includegraphics[width=0.45\linewidth]{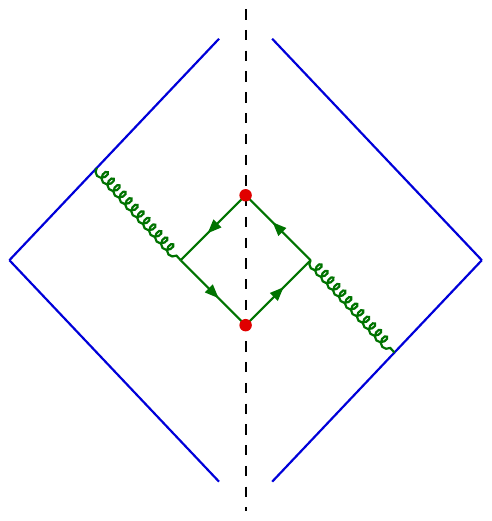}
    }
    \hfill
    \subfloat[\label{fig:penrose}]{
        \includegraphics[width=0.45\linewidth] {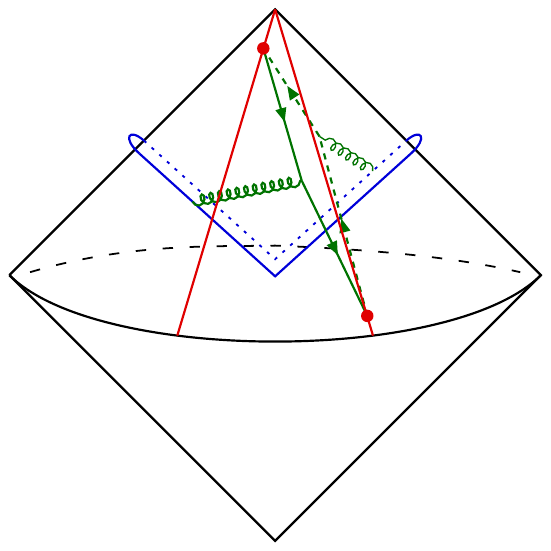}
    }

    \caption{(a) Cut diagram for the leading IR-divergent contribution in pQCD: a soft gluon radiated by the hard dipole splits into a $q\bar q$ pair hitting the two detectors (red dots). (b) The same process in spacetime: the divergence arises from the boundary of the light-ray integrals defining the two charge detectors.
    }
    \label{fig:penrose-feynman}
\end{figure}

\head{Dual Interpretation of the IR Divergence}
At the two-loop order in pQCD, the divergence in~\eqref{eq:qqcdiv} originates from the process (cf.~Fig.~\ref{fig:feynman})
\begin{equation}
e^+ e^- \to q + \bar q  +  g^*  \; (   \to q^\prime + \bar{q}^\prime )
\end{equation}
where $g^*$ is an off-shell soft gluon, radiated coherently by the hard $q\bar q$ dipole, that subsequently splits, at any point ${n}^\mu$ on the celestial sphere, into the correlated $q^\prime \bar{q}^\prime$ pair.
The correlation between the two hard quarks contributes only at $z=1$ (and their self-correlations at $z=0$), while the correlations between a hard quark and either soft quark cancel after exchanging the soft momenta~\cite{Chen:QQCNLO}. For $0<z<1$ the divergence is therefore entirely due to the charge correlation within the soft pair.
Since the gluon, unlike the soft quarks it splits into, carries no electric charge, the measurement is not inclusive over the degenerate final states. This leads to a violation of the Kinoshita-Lee-Nauenberg theorem~\cite{Kinoshita:1962ur,Lee:1964is}, resulting in the soft divergence of Eq.~\eqref{eq:qqcdiv}~\cite{supplemental}.
While relatively simple at two loops, analogous IR divergences can arise at any stage of the shower evolution in pQCD, and are tightly linked to the precise distribution of soft gluons on the celestial sphere, and their splitting into $q\bar q$, as a function of their energy scale $\mu$, as displayed in Fig.~\ref{fig:evolution}. The infrared unsafety of the QQC implies that it depends logarithmically on the infrared cutoff on such energy scale, which can be predicted in pQCD from the corresponding scale evolution.
To leading order in color, this evolution is described by a dipole cascade~\cite{Dasgupta:2001sh}, encoded in the Banfi-Marchesini-Smye (BMS) equation~\cite{Banfi:2002hw,supplemental}
\begin{align}
\frac{\partial S_{ij}}{\partial t}  &= \int_{S^2} \! \frac{d^2 {n}_k}{4\pi}\, w_{ij,k}\left(  S_{ik} S_{kj} - S_{ij} \right),
\label{eq:ngl}\\
w_{ij,k}&=\frac{n_i\cdot n_j}{(n_i\cdot n_k)(n_k\cdot n_j)}\,,\nn
\end{align}
where $w_{ij,k}$ is the eikonal soft factor, $S_{ij}=S_{ij}(t)$ is the generating functional for soft gluons of energy between $\mu$ and $Q$ radiated off a color dipole $\{ij\}$, and the evolution time is $t=\int_\mu^Q \frac{d\mu'}{\mu'}\abar(\mu')$ with $\abar=\alpha_s N_c/\pi$.
Eq.~\eqref{eq:ngl} underlies the leading-logarithmic resummation of non-global jet observables at colliders~\cite{Dasgupta:2001sh,Banfi:2002hw}. There, radiation into a region of the sphere is vetoed, which adds to~\eqref{eq:ngl} a virtual term proportional to $S_{ij}$ integrated over the vetoed region. The QQC, instead, does not veto radiation anywhere, and the angular integral extends over the whole sphere $S^2$.

In the case of the QQC, any of the soft gluons described by~\eqref{eq:ngl} can subsequently split into the correlated $q^\prime \bar{q}^\prime$ pair.
The QQC measurement (${\cal M}_{ab}$) of the charge correlation between two soft quarks $q^\prime \bar{q}^\prime$ is, at leading order in color, sensitive exclusively to the dipole $\{ab\}$ that has emitted the pair, so that it acts as differentiation:
${\cal M}_{ab} [ S_{ik} S_{kj}] = {\cal M}_{ab} [ S_{ik}  ] S_{kj}  +S_{ik}  {\cal M}_{ab} [ S_{kj}]$.
This fact, combined with the unitarity condition ($S_{ij}=1$ when no measurement is present), linearizes the evolution kernel
\begin{align}\label{eq:bfkl}
\frac{\partial {\cal M}_{ab}[S_{ij}]}{\partial t}  = \int_{S^2} &\! \frac{d^2 {n}_k}{4\pi}\, w_{ij,k}
\\
&\hspace{-0.2cm}\times \Big[ {\cal M}_{ab} [S_{ik}] +  {\cal M}_{ab}[ S_{kj}]
-  {\cal M}_{ab}[S_{ij}] \Big]\,.\notag
\end{align}
The latter is dual, via a stereographic projection of the celestial sphere onto the transverse plane~\cite{Marchesini:2003nh,Hatta:2008st,Caron-Huot:2015bja}, to the well known BFKL equation~\cite{Kuraev:1977fs,Balitsky:1978ic} which governs the high-energy limit of scattering amplitudes.
Therefore, the QQC provides an observable-level linearization of the BMS equation, significantly simplifying its solution. A similar phenomenon was previously observed in the study of the multiplicity of heavy-quark pairs~\cite{Marchesini:2003nh,Marchesini:2004ne}.

Although Eq.~\eqref{eq:bfkl} gives a physical intuition of the origin of the IR sensitivity of the QQC, the infrared divergence has another interesting interpretation from the spacetime and operator perspectives.
While the local correlator $\langle JJJJ \rangle$, underlying Eq.~\eqref{eq:qqc-def}, has no infrared divergences~\cite{Belitsky:2013xxa,Chicherin:2020azt,Chen:2025ffl,Chen:2026lsc}, the divergence of QQC comes from the boundary of light-ray integrals, where one current operator approaches future temporal infinity and the other approaches spatial infinity (cf.~Fig.~\ref{fig:penrose}).

The convergence of two light-ray integrals is thoroughly studied in conformal theories~\cite{Kologlu:2019bco}, and encapsulated in the necessary condition $j_1+j_2 > j_*+1$. Here $j_1, j_2$ are the spins of the local operators and $j_*$ is the Regge intercept,
$j_*=1+4\ln 2 \frac{\alpha_s N_c}{\pi}+\mathcal{O}(\alpha_s^2) > 1$~\cite{Kuraev:1977fs,Balitsky:1978ic}. Since the QQC is built out of two detectors with $j_1=j_2=1$, the above convergence condition is violated in pQCD.

\begin{figure}[htbp]
    \centering
    \includegraphics[width=0.85\linewidth]{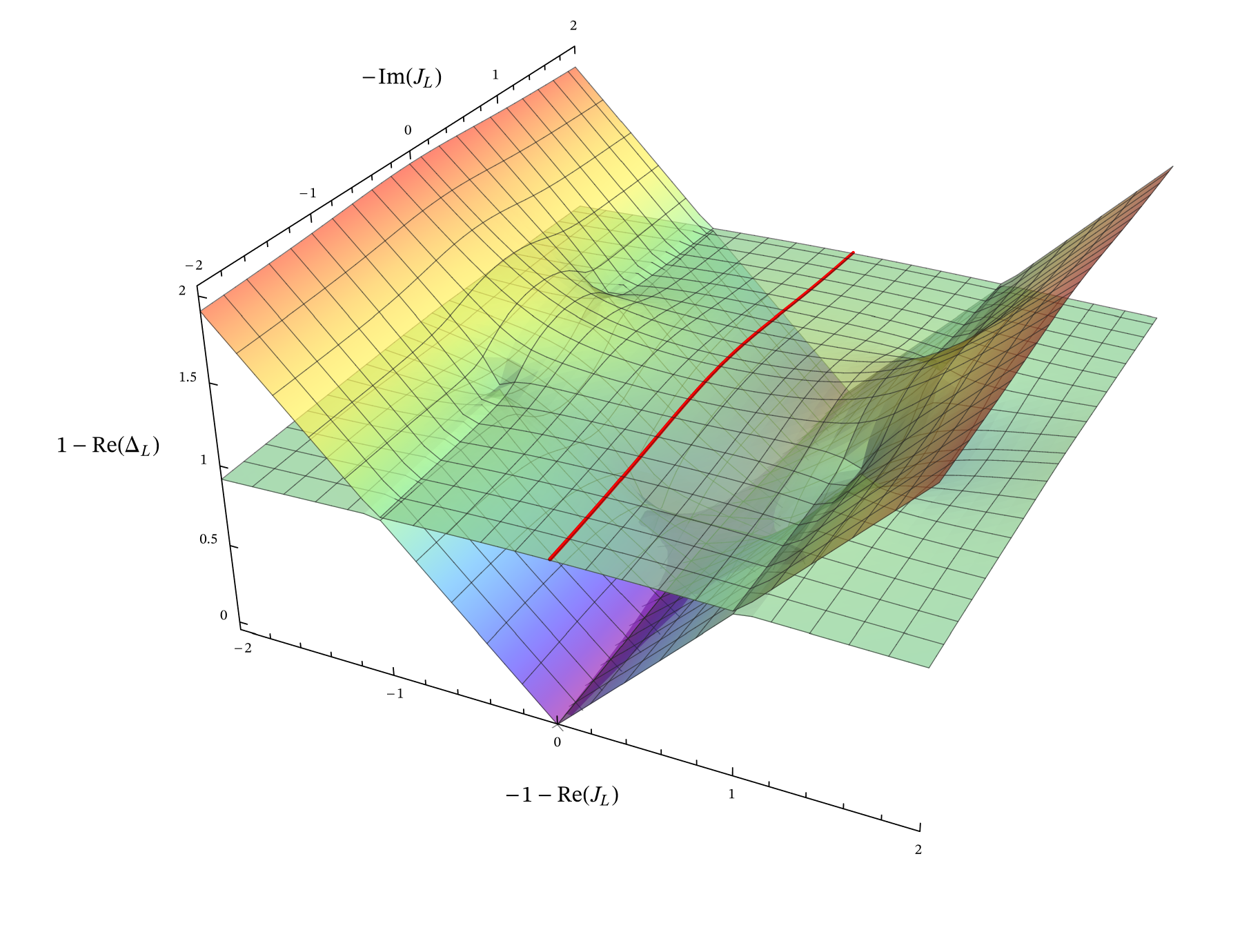}
    \caption{An illustration of the leading order spectrum of the Yang-Mills theory in the complex $\{\Delta_L,J_L\}$ space. The nearly flat sheet is the BFKL trajectory and the red line marks the principal series $J_L=-1+i\nu$, along which the BFKL detector has the largest $1-\mathrm{Re}(\Delta_L)$.}
    \label{fig:trajectory}
\end{figure}

To visualize this, we make use of the Chew-Frautschi plot in Fig.~\ref{fig:trajectory}, where the detector operator $\cQ_P(n)$, obtained by evaluating Eq.~\eqref{eq:charge-detector-def} with partonic fields, sits at $\{\Delta_L=0,J_L=-2\}$.
One can then decompose the product $\cQ_P(n_1) \cQ_P(n_2)$ into a light-ray operator product expansion~\cite{Kologlu:2019mfz,Chang:2020qpj} in terms of operators at different $J_L$ at $\Delta_L=0$, which is degenerate with the BFKL trajectory. The infrared divergence is therefore associated with the mixing of the $\cQ_P(n_1) \cQ_P(n_2)$ operator with those along the BFKL trajectory defined by~\cite{Chang:2025zib}
\begin{align}\label{eq:BFKL-op}
\cD_{J_L}^{\BFKL}(n) = \cP_{J_L}^{n}\left[ \colon\!\cN^a(n_1) \cN^a(n_2)\colon\!\right]\,,
\end{align}
where $J_L$ is the longitudinal boost spin of the detector operator, namely $\cD_{J_L}^{\BFKL}(\lambda n)=\lambda^{J_L} \cD_{J_L}^{\BFKL}(n)$.
 $\cP_{J_L}^{n}$ is the celestial integration
\begin{align}\label{eq:PL}
\cP_{J_L}^{n}[f] &=
\frac{\Gamma(J_L+d-2)}{\Gamma(\frac{J_L+d-2}{2})^2}\\&\times
\int \!  d^{d-2} {n}_1 d^{d-2} {n}_2 \!
\left[\frac{(2n\cdot n_1)(2n\cdot n_2)}{2n_1\cdot n_2}\right]^{\frac{J_L}{2}} \!\!\! f,\notag
\end{align}
where $d^{d-2} n_i$ is the measure on the celestial sphere $S^{d-2}$.
The color detector $\cN^a$ is, analogously to \eqref{eq:charge-detector-def}, the light transform of the color current operator %
\begin{equation}
J_\mu^a =
f^{abc} A^{b\rho} F^c_{\rho\mu}
+ \bar{\psi}\gamma_\mu T^a\psi\,.
\end{equation}
When acting on a state of partons with directions $\vec{n}_i$, it measures the color charge $\mathbf{T}_i^a$ flowing in each direction, so that $\colon\!\cN^a(n_1) \cN^a(n_2)\colon$ measures the color correlations $\mathbf{T}_i\cdot\mathbf{T}_j$, $i\neq j$, i.e.\ the density of color dipoles on the celestial sphere.
At leading order in $\alpha_s$, the $q\bar q$ dipole gives~\cite{supplemental} $\langle \cD^{\BFKL}_{J_L}(n)\rangle = -2C_F\, (2n\cdot q)^{J_L}(q^2)^{-J_L/2}+\mathcal{O}(\epsilon)$. %
The BFKL detector plays an important role in understanding the evolution of hadron multiplicity~\cite{Chang:2025zib}, 
the leading power correction to the EEC in~\cite{Chen:2026hmd}, as well as the detector matching from massive hadrons to the perturbative Yang-Mills theory~\cite{Homrich:2026hih}.

\head{Celestial harmonic analysis}
A precise formulation of the mixing, starting from the OPE of the $\cQ_P(n_1) \cQ_P(n_2)$ operator, is generally very complicated. Instead, here we follow an alternative approach and consider its principal series representation~\cite{Dobrev:1977qv,Karateev:2018oml}, to perform a harmonic partial wave decomposition of $\mathrm{QQC}(z)$ in terms of a complete basis of functions of complex Lorentz spin $J_L$. This will allow us to achieve a simple formulation of the mixing and analytically derive the scale evolution of the non-perturbative contribution to the QQC.
This is close in spirit to what is done in CMB analyses~\cite{Planck:2018vyg}, where one defines a power spectrum of a two-point correlator in terms of spherical harmonics.
In our case, however, we use a partial wave decomposition that respects the full Lorentz symmetry SO(1,3) instead of its subgroup SO(3). This was used in conformal theories to prove the convergence of the light-ray OPE of two energy detectors~\cite{Kologlu:2019mfz}.

We define the \emph{celestial spectrum} of $\mathrm{QQC}(z)$ as
\begin{align}\label{eq:spin-spectrum}
\QQCconj(J_L)= \int_0^1 dz \, w(z) \cK_{J_L}(z) \mathrm{QQC} (z)\,,
\end{align}
where $w(z) = z^{\frac{3d-8}{2}}(1-z)^{\frac{d-4}{2}}$ and the kernel $\cK$ reads (cf.~\cite{supplemental})
\begin{align}\label{eq:kernel}
\hspace{-0.15cm}\cK_{J_L}(z) = \frac{z^{\frac{4-2d-J_L}{2}}}{\Gamma\left(\frac{d-2}{2}\right) }  {}_2F_1\Big(-\frac{J_L}{2}, -\frac{J_L}{2}; \frac{d-2}{2}; 1\!-\!z\Big)\,.
\end{align}
$\QQCconj(J_L)$ encodes the QQC information in $J_L$ space and it is directly measurable at colliders, 
by weighting each pair of particles $\{i,j\}$ in an event by $e_ie_j\, w(z_{ij})\cK_{J_L}(z_{ij})$ (with $d=4$). $\mathrm{QQC}(z)$ is then obtained as the inverse of Eq.~\eqref{eq:spin-spectrum}~\cite{supplemental}.
In pQCD, the celestial spectrum reads
\begin{align}\label{eq:spectrum-pole}
\QQCconj_P(J_L) &=
\left(\frac{\alpha_s}{4\pi}\right)^2 \frac{C_F\,\mathcal{Q}_2}{16\pi^2\,\epsilon}\, S(\nu)+ \mathcal{O}(\epsilon^0, \alpha_s^3)\,,\\
S(\nu) &= \frac{\pi^2(3\nu^2+11)\tanh(\pi\nu/2)\,\mathrm{sech}(\pi\nu/2)}{\nu(\nu^2+4)}\,.\nn
\end{align}
The spectrum of the pole is finite and positive on the whole principal series, with $S(0)=11\pi^3/8$, and decays exponentially at large $\nu$.

At operator level, the harmonic analysis corresponds to projecting $\cQ(n_1)\cQ(n_2)$ using the celestial integration~\eqref{eq:PL}
\begin{align}\label{eq:DQQC}
\cD^{\mathrm{QQC}}_{J_L}(n) = \cP_{J_L}^{n}[ \cQ(n_1) \cQ(n_2)]\,,
\end{align}
whose expectation value~\eqref{eq:qqc-def} is
\begin{align}\label{eq:DQQC-spectrum}
\langle \cD^{\mathrm{QQC}}_{J_L}(n) \rangle = 16\pi^2\, \frac{(2n\cdot q)^{J_L}}{(q^2)^{J_L/2}}\, \QQCconj(J_L) + \mathcal{O}(\epsilon)\,.
\end{align}
Besides encoding the properties of the observable under Lorentz boosts, the transform from $z$ to $J_L$ space has a key mathematical property, in that it diagonalizes the evolution of the BFKL detector operator~\eqref{eq:BFKL-op}.
This will be instrumental in the calculation of the scale evolution.\\

\head{Renormalization and factorization}
In high-energy scattering, the hadronic observable $\langle \cD^{\mathrm{QQC}_H}_{J_L} \rangle$ matches onto partonic detector operators with the same Lorentz spin $J_L$~\cite{Chang:2025zib}, where the dominant contribution is the detector with the largest dimension $1-\Delta_L$, i.e.\ the top trajectory in the Chew-Frautschi plot of Fig.~\ref{fig:trajectory}. On the principal series $J_L=-\frac{d-2}{2}+i\nu$, the top trajectory corresponds to the BFKL detector $\cD_{J_L}^{\BFKL}$, while the contributions of the DGLAP detectors are suppressed by powers of $\Lambda_{\rm QCD}/Q$.

The renormalized BFKL detector is~\cite{Chang:2025zib}
\begin{align}\label{eq:BFKL-ren}
\hspace{-0.2cm}[\cD^\BFKL_{J_L}]_R \!=\! \left(1-\frac{\alpha_s}{4\pi} \frac{\gamma_\BFKL(J_L)}{\epsilon} \right) \cD^\BFKL_{J_L} + \mathcal{O}(\alpha_s^2)\,,
\end{align}
where the BFKL eigenvalue reads~\cite{supplemental} %
\begin{align}\label{eq:gammaBFKL}
\gamma_\BFKL(J_L)&=-2C_A\,\chi(-J_L/2)\,,\\
\chi(\gamma)&=2\psi(1)-\psi(\gamma)-\psi(1-\gamma)\,,\nn
\end{align}
with $\chi$ being the eigenvalue of Eq.~\eqref{eq:bfkl}.
On the principal series $\gamma_\BFKL(J_L)$ is real, it equals $-8C_A\ln 2$ at $J_L=-1$ and it vanishes at $\nu=\nu_*\simeq 1.2751$.

The renormalized QQC detector in pQCD follows from Eqs.~\eqref{eq:spectrum-pole} and~\eqref{eq:DQQC-spectrum}, together with the tree-level matrix element of $\cD^\BFKL_{J_L}$. The pole is entirely absorbed into the BFKL detector, namely
\begin{align}\label{eq:QQC-ren}
    [\cD^{\mathrm{QQC}_P}_{J_L}]_R\! = \!\cD^{\mathrm{QQC}_P}_{J_L} + \left(\frac{\alpha_s}{4\pi}\right)^2\frac{\mathcal{Q}_2\, S(\nu)}{2\,\epsilon}\, \cD^{\BFKL}_{J_L} + \mathcal{O}(\alpha_s^3),
\end{align}
with a mixing coefficient that is independent of the color factors. At two loops, the renormalization simply removes the measurement on the soft $q'\bar q'$ pair.

The linear renormalization-group equation at the leading-logarithmic (LL) order is (with $a_s\!=\!\alpha_s(\mu)/(4\pi)$)
\begin{align}\label{eq:RG}
    \mu \frac{d}{d\mu} \begin{pmatrix}
      \vspace{0.1cm}  [\cD^{\mathrm{QQC_P}}_{J_L}]_R\\
        [\cD^\BFKL_{J_L}]_R
    \end{pmatrix}
    = \begin{pmatrix}
       \vspace{0.1cm} 0 & -2a_s^2\,\mathcal{Q}_2 S(\nu)\\
        0 & 2a_s\,\gamma_\BFKL(J_L)
    \end{pmatrix}
    \begin{pmatrix}
       \vspace{0.1cm} [\cD^{\mathrm{QQC_P}}_{J_L}]_R\\
        [\cD^\BFKL_{J_L}]_R
    \end{pmatrix}\,.
\end{align}

\head{Detector matching and hadronic QQC}
The explanation of the QQC divergence in terms of the mixing of the corresponding detector operator with the BFKL operator suggests a simple description for the QQC at the hadron level.
This can be obtained by detector matching of the former $\cD^{\mathrm{QQC_H}}_{J_L}$ to the parton level counterpart $\cD^{\mathrm{QQC_P}}_{J_L}$. With LL accuracy, we can write
\begin{align}\label{eq:factorization}
    \cD^{\mathrm{QQC_H}}_{J_L} = &\,\,[\cD^{\mathrm{QQC_P}}_{J_L}]_R(\mu) \\&+ C(J_L;\mu)\, [\cD^{\BFKL}_{J_L}]_R(\mu)\,+ \dots,\nn
\end{align}
where $C(J_L;\mu)$ is a non-perturbative matching coefficient.
The physical interpretation is that, with LL approximation, all IR-safe charge correlations are reproduced by the partonic detectors, and the only new structure required by the IR divergence is the BFKL detector.
Unlike in usual IR-safe observables, the latter non-perturbative part is not power suppressed.
The dots in Eq.~\eqref{eq:factorization} indicate subleading non-perturbative corrections that are not logarithmically enhanced, such as shifts of the partonic charge in the hadronization process~\cite{Brodsky:1977bs,Collins:2023cuo,Ke:2026zia}, and terms suppressed by powers of $\Lambda_{\rm QCD}/Q$.

The $\mu$-independence of Eq.~\eqref{eq:factorization} and the RG equation~\eqref{eq:RG} imply, at LL accuracy,
\begin{align}\label{eq:C-RG}
\mu\frac{d C(J_L;\mu)}{d\mu} = -2a_s\,\gamma_\BFKL(J_L)\, C(J_L;\mu)\,,
\end{align}
whose solution with one-loop running of $\alpha_s$ reads
\begin{align}\label{eq:C-LL}
C(J_L;Q) &= U(Q,\mu_0)\,C(J_L;\mu_0)\,,\nn\\
U(Q,\mu_0)&=\left[\frac{\alpha_s(Q)}{\alpha_s(\mu_0)}\right]^{\frac{\gamma_\BFKL(J_L)}{\beta_0}}\,,
\end{align}
with $\beta_0=\frac{11}{3}C_A-\frac{4}{3}T_F n_f$. 
Choosing $\mu=Q$ in Eq.~\eqref{eq:factorization} removes all large logarithms from the partonic matrix elements, so that the $Q$ dependence of the non-perturbative contribution to the hadronic QQC spectrum is entirely predicted by $U$.
One can then proceed by extracting $C(J_L;\mu_0)$ from experimental data at a reference perturbative scale $\mu_0$, and predict its $Q$ dependence in pQCD. In~\cite{supplemental} we show that, in the perturbative regime, $C(J_L;\mu)$ can be also interpreted as the celestial partial-wave coefficient of the charge-charge correlation in the QCD vacuum in the presence of a pair of light-like Wilson lines.
The off-diagonal entry of Eq.~\eqref{eq:RG} would add an inhomogeneous term $2a_s^2\mathcal{Q}_2S(\nu)$ to Eq.~\eqref{eq:C-RG}. This term is of the same order as the two-loop anomalous dimension of the BFKL detector, and thus can be neglected at LL~\cite{supplemental}.\\

\head{Validation against Monte Carlo simulation}
In order to test our prediction~\eqref{eq:C-LL} for the scale dependence, we compare it to a full Monte Carlo simulation~\cite{Dasgupta:2001sh} of the non-linear BMS evolution equation~\eqref{eq:ngl}, as implemented in the program \textsc{Gnole}~\cite{Banfi:2021xzn,Banfi:2021owj}.
The calculation retains the full LL and large-$N_c$ in the description of the dipole cascade. The evolution starts at $\mu=Q$ with a back-to-back $q\bar{q}$ event, and proceeds until $\mu=\mu_0 \ll Q$ by continuously splitting color dipoles into two adjacent new ones that carry on emitting incoherently~\cite{Dasgupta:2001sh}. At $\mu=\mu_0$, a correlated fermion pair is emitted additively over the surviving dipoles using the full $q\bar{q}$ matrix element~\cite{Catani:1999ss}, and we directly histogram its contribution to the quantity $\QQCconj(J_L)$ as a function of $\nu$ (with $J_L=-1+i\nu$). This corresponds to calculating the scale evolution of the IR divergent term of the QQC. We then consider the ratio of the predictions at $\mu=Q$ and $\mu=\mu_0$, to be compared to the scale dependence in Eq.~\eqref{eq:C-LL}.

\begin{figure}[t]
 \centering
 \includegraphics[width=1.0\linewidth]{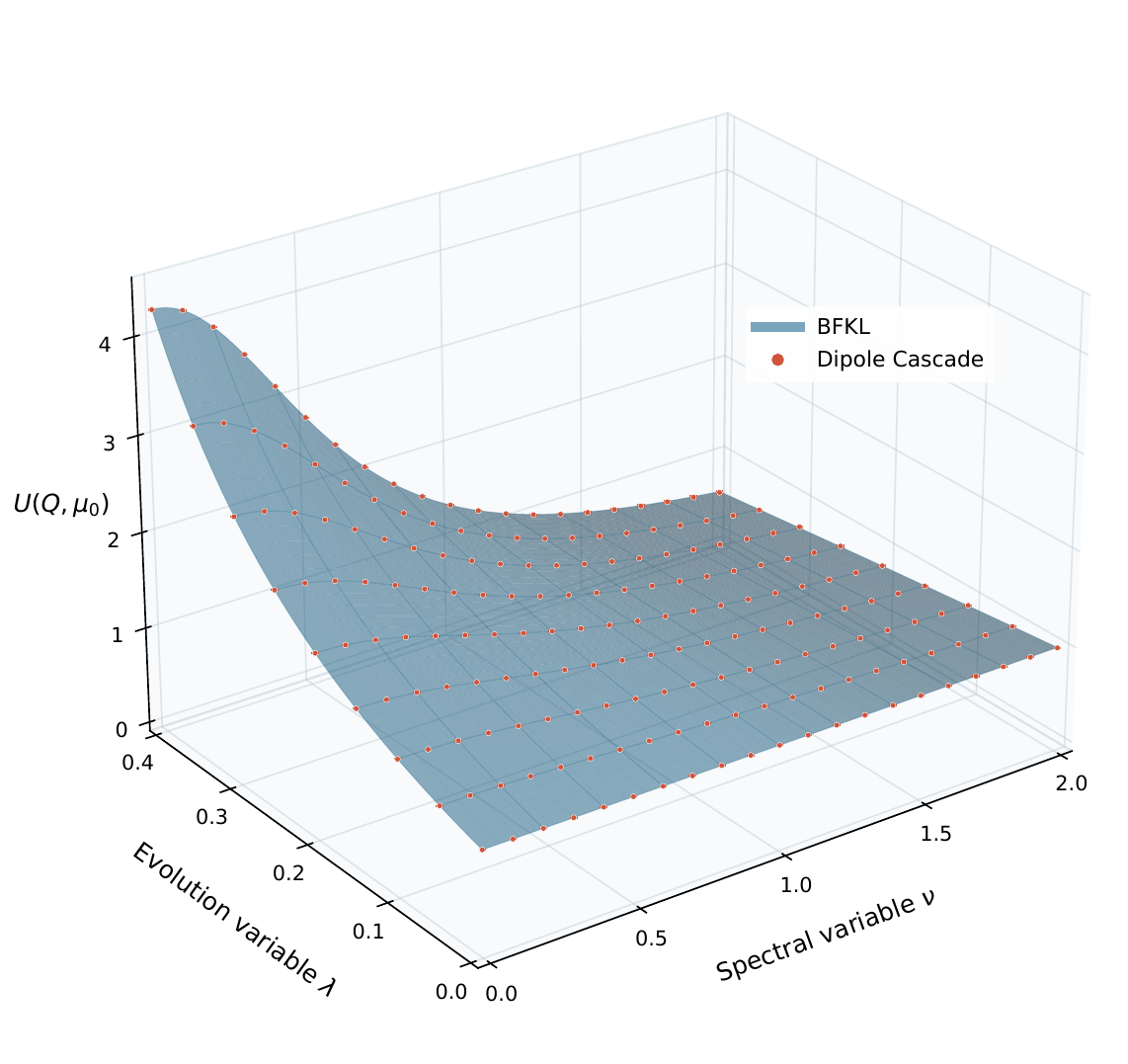}
 \caption{Comparison of the analytic evolution $U(Q,\mu_0)$ to a Monte Carlo simulation, with $\lambda=\alpha_s(Q)\ln\frac{Q}{\mu_0}$.}
 \label{fig:gnole-comparison}
\end{figure}

The comparison is shown in Fig.~\ref{fig:gnole-comparison}, which displays the numerical and analytic predictions in the range $0\leq\nu\leq2$ and $0\leq\lambda=\alpha_s(Q)\ln\frac{Q}{\mu_0}\leq0.4$, showing excellent agreement. This test shows how the measurement of the QQC linearizes the BMS evolution equation, in line with the prediction from the BFKL equation~\eqref{eq:C-LL}.

\head{Outlook}
We have shown that the IR unsafety of the charge-charge correlator in the bulk ($0<z<1$) is not an obstacle to the precise description of this observable but rather a new window into hadronization dynamics. Through a combination of celestial harmonic analysis and detector matching, we have shown that the IR unsafety of the QQC can be factorized into a non-perturbative function, to be extracted from data, and a renormalized matrix element of the BFKL detector that can be predicted in pQCD. Importantly, this is sufficient to predict the scale evolution of the QQC using perturbative methods.
The same framework applies to correlations of any other conserved charge, such as baryon number or strangeness, and can be extended to deep-inelastic scattering and hadron collisions, where we expect the same function $C(J_L)$ to enter through the corresponding color dipoles. 
An experimental measurement of the celestial spectrum $\QQCconj(J_L)$ is straightforward, since it only requires weighting particle pairs by a known kernel, and could be performed with archived LEP data~\cite{Electron-PositronAlliance:2019cpi} and at future lepton colliders.
On the theory side, natural next steps are the inclusion of subleading effects in Eq.~\eqref{eq:factorization}, including the NLL evolution and other subleading non-perturbative effects. 
A further interesting direction will be the operatorial definition of the coefficient $C(J_L;\mu_0)$ in terms of fundamental fields, thereby extending the perturbative definition given in~\cite{supplemental} to the non-perturbative regime.
This will be crucial to make it amenable to future lattice field theory calculations.

\head{Acknowledgments}
We thank Cyuan-Han Chang, David Simmons-Duffin and Iain Stewart for helpful discussions, and Gavin Salam for bringing to our attention  the work of Ref.~\cite{Marchesini:2003nh}.
HC is supported by the U.S. Department of Energy, Office of Science, Office of Nuclear Physics under grant Contract Number DESC0011090. HXZ is supported by National Natural Science Foundation
of China (NSFC) under Grant No. 12425505.
The work of PM is funded by the European Union (ERC, grant agreement No. 101044599). Views and opinions expressed are however those of the authors only and do not necessarily reflect those of the European Union or the European Research Council Executive Agency. Neither the European Union nor the granting authority can be held responsible for them. We would like to thank the Erwin Schrödinger International 
Institute for Mathematics and Physics (ESI) for hospitality during the program 
``New Paradigms for Harnessing Quantum Field Theory at Colliders”, where part of this 
work was completed.
AI tools were used in editing the text and in producing the plotting scripts for the figures reported in this article.

\head{Note added} The results of this Letter were first presented publicly at conferences~\cite{Zhu:Strings2026,Zhu:ICTPSAIFR2026}. A similar connection was subsequently reported in Ref.~\cite{Yu:2026suo}, which appeared while this manuscript was being finalized.

\bibliography{refs}%

\onecolumngrid
\clearpage
\setcounter{equation}{0}
\renewcommand{\theequation}{S\arabic{equation}}
\renewcommand{\theHequation}{S\arabic{equation}}

\section*{Supplemental Material}

\subsection{The two-loop infrared pole}
We briefly summarize the derivation of Eq.~\eqref{eq:qqcdiv}, while the complete next-to-leading-order result for the QQC will be given in~\cite{Chen:QQCNLO}. For $0<z<1$, the only uncanceled pole comes from the region in which both members of a secondary $q'\bar q'$ pair become soft at a fixed opening angle. Taking the hard momenta $p=\frac{Q}{2}(1,\vec{n})$, $\bar p=\frac{Q}{2}(1,-\vec{n})$ and parametrizing the soft momenta as $k_1=Eu\,(1,\vec{v}_1)$, $k_2=E(1-u)(1,\vec{v}_2)$, with $\vec{v}_1\cdot\vec{v}_2=1-2z$, the tree-level soft $q'\bar q'$ current~\cite{Catani:1999ss} gives the squared matrix element
\begin{align}
\mathcal{S}_{q'\bar q'}=\frac{2g_s^4C_FT_F}{E^4}\left[\frac{1}{u(1-u)z
[1-(u \vec{n}\cdot\vec{v}_1 +(1-u)\vec{n}\cdot\vec{v}_2)^2]}-\frac{(\vec{n}\cdot\vec{v}_1-\vec{n}\cdot\vec{v}_2)^2}{z^2 [1-(u \vec{n}\cdot\vec{v}_1 +(1-u)\vec{n}\cdot\vec{v}_2)^2]^2}\right],
\end{align}
In $d$ dimensions, the soft-energy integral gives $\mu^{4\epsilon}\int_0^{\Lambda}dE\,E^{-1-4\epsilon}=-\frac{1}{4\epsilon}+\dots$, while the angular and remaining energy-fraction integrals are finite at fixed $0<z<1$. Multiplying by the charge weight $-2e_{f'}^2$ of the ordered soft pair and summing over $f'$, we obtain 
\begin{equation}
\QQC_P(z)\big|_{\rm pole}=\frac{a_s^2}{16\pi^2\epsilon}\,C_F\mathcal{Q}_2\,F(z)
\end{equation}
with
\begin{align}
F(z)=8\int_0^1 du\left\langle \frac{1}{z [1-(u \vec{n}\cdot\vec{v}_1 +(1-u)\vec{n}\cdot\vec{v}_2)^2]}-\frac{u(1-u)(\vec{n}\cdot\vec{v}_1-\vec{n}\cdot\vec{v}_2)^2}{z^2[1-(u \vec{n}\cdot\vec{v}_1 +(1-u)\vec{n}\cdot\vec{v}_2)^2]^2}\right\rangle_{\vec{n}}\,,
\end{align}
where $\langle\cdot\rangle_{\vec{n}}$ denotes the average over the orientation of the hard axis, which reproduces Eqs.~\eqref{eq:qqcdiv} and~\eqref{eq:Fz}. The result agrees with the complete two-loop calculation~\cite{Chen:QQCNLO}, where the remaining poles cancel and the coupling is renormalized in the $\overline{\rm MS}$ scheme. 

\subsection{Celestial harmonic analysis}
The kernels~\eqref{eq:kernel} are the eigenfunctions of the Casimir operator of the Lorentz group $SO(1,d-1)$ acting on a pair of detectors with homogeneity $2-d$, which are regular in the back-to-back limit $z\to1$. Using the Euler transformation of the ${}_2F_1$ function, one finds $\cK_{J_L}(z)=\cK_{2-d-J_L}(z)$, so that $\cK_{J_L}$ is invariant under the shadow reflection $J_L\to 2-d-J_L$ and is real on the principal series $J_L=\tfrac{2-d}{2}+i\mathbb{R}$. The kernels form a complete orthogonal basis,
\begin{align}
\int_0^1 dz\, w(z)\,\cK_{J_L}(z)\,\cK_{J_L'}(z)=2\pi\, n(J_L)\,\delta(\nu-\nu')\,,\qquad J_L=\tfrac{2-d}{2}+i\nu,\ J_L'=\tfrac{2-d}{2}+i\nu',\ \nu,\nu'>0\,,
\end{align}
with the Plancherel normalization $n(J_L)$ given by
\begin{align}\label{eq:nJ}
 n(J_L)= \frac{4 \pi \csc \left(\frac{\pi}{2}   \left(d+2 J_L\right)\right)}{\left(d+2
   J_L-2\right) \Gamma \left(-\frac{J_L}{2}\right){}^2 \Gamma \left(\frac{d+J_L-2}{2}
   \right){}^2}\,,
\end{align}
which reduces to $n(-1+i\nu)=\coth(\frac{\pi\nu}{2})/(\pi\nu)$ in $d=4$.
The $\mathrm{QQC}(z)$ is obtained as the inverse of Eq.~\eqref{eq:spin-spectrum}
\begin{align}\label{eq:principal-series}
\QQC(z) = \int_{\Gamma_+} \frac{d J_L}{2\pi i}\, \frac{\QQCconj(J_L)}{n(J_L)} \, \cK_{J_L}(z) \,,
\end{align}
where the integration contour $\Gamma_+$ is $J_L =-\frac{d-2}{2}+i \mathbb{R}_+$, which is the location of the principal series representation~\cite{Dobrev:1977qv,Karateev:2018oml}.
We have verified Eqs.~\eqref{eq:principal-series} and~\eqref{eq:nJ} numerically, both in $d=4$ and for non-integer $d$.
The spectrum of the pole, Eq.~\eqref{eq:spectrum-pole}, follows from $\int_0^1 dz\, z^{-J_L/2}{}_2F_1(-\frac{J_L}{2},-\frac{J_L}{2};1;1-z)\,F(z)=S(\nu)$ at $J_L=-1+i\nu$. Inserting it into Eq.~\eqref{eq:principal-series} reproduces $F(z)$.

The relation~\eqref{eq:DQQC-spectrum} between the celestial projection~\eqref{eq:DQQC} and the spectrum follows from the identity, valid in $d=4$ for $n=(1,\vec{n})$,
\begin{align}
\frac{\Gamma(J_L+2)}{\Gamma(1+\frac{J_L}{2})^2}\int d^2 n_1\, d^2n_2\,\delta\Big(z-\frac{1-\vec{n}_1\cdot\vec{n}_2}{2}\Big)\left[\frac{(2n\cdot n_1)(2n\cdot n_2)}{2n_1\cdot n_2}\right]^{\frac{J_L}{2}}
=2^{4+J_L}\pi^2\, w(z)\cK_{J_L}(z)\,.
\end{align}
For a general frame, Lorentz covariance gives the prefactor $(2n\cdot q)^{J_L}(q^2)^{-J_L/2}$ in Eq.~\eqref{eq:DQQC-spectrum}.

\subsection{BFKL detector, mixing and renormalization group}
At tree level, the action of $\colon\!\cN^a(n_1)\cN^a(n_2)\colon$ on the $q\bar q$ state gives $2\,\mathbf{T}_q\cdot\mathbf{T}_{\bar q}=-2C_F$ times delta functions that fix the directions of the quarks. For the $-g^{\mu\nu}$ contraction in Eq.~\eqref{eq:qqc-def}, the correlation function is isotropic, and the four-dimensional tree-level result in the center-of-mass frame is
\begin{align}
\langle\cD^\BFKL_{J_L}(n)\rangle_{\rm tree}=-2C_F\,\frac{\Gamma(J_L+2)}{\Gamma(1+\frac{J_L}{2})^2}\,\frac{1}{2}\int_{-1}^{1}d\cos\theta\,(\sin^2\theta)^{\frac{J_L}{2}}=-2^{J_L+1}C_F\,.
\end{align}
Combining Eqs.~\eqref{eq:spectrum-pole} and~\eqref{eq:DQQC-spectrum}, the pole of the partonic QQC detector is 
\begin{align}
\langle \cD^{\mathrm{QQC}_P}_{J_L}\rangle|_{\rm pole}=2^{J_L}\,\frac{a_s^2}{\epsilon}\,C_F\mathcal{Q}_2S(\nu)=-\frac{a_s^2}{\epsilon}\,\frac{\mathcal{Q}_2S(\nu)}{2}\,\langle\cD^\BFKL_{J_L}\rangle_{\rm tree}\,,
\end{align}
which leads to our proposed Eq.~\eqref{eq:QQC-ren}. The $C_F$ dependence cancels, and the color factor of the soft-gluon emission is carried by the BFKL detector, and the mixing coefficient only knows about the splitting of a soft gluon into a $q'\bar q'$ pair of charge $e_{f'}$.

Since the bare operators are $\mu$-independent, %
Eq.~\eqref{eq:QQC-ren} gives the off-diagonal entry of Eq.~\eqref{eq:RG}. Eq.~\eqref{eq:BFKL-ren} gives $\mu\, d[\cD^\BFKL_{J_L}]_R/d\mu=2a_s\gamma_\BFKL[\cD^\BFKL_{J_L}]_R$~\cite{Chang:2025zib}, which agrees with the linearized BMS equation~\eqref{eq:bfkl} since $\partial_t=-\abar^{-1}\mu\partial_\mu$ and $2a_s\gamma_\BFKL=-\abar\,\chi(-J_L/2)$. The LL solution Eq.~\eqref{eq:C-LL} follows from Eq.~\eqref{eq:C-RG} with $\mu\, da_s/d\mu=-2\beta_0a_s^2$. %
The normalization of the linearized BMS kernel can be checked directly: after the stereographic projection $\vec{n}\mapsto x\in\mathbb{C}$,
\begin{equation}
    w_{ij,k}\,\frac{d^2n_k}{4\pi}=\frac{|x_i-x_j|^2\, d^2x_k}{2\pi|x_i-x_k|^2|x_k-x_j|^2} \,, \qquad \frac{n_i\cdot n_j}{(n_i\cdot n)(n_j\cdot n)}=\frac{|x_i-x_j|^2}{2}
\end{equation}
for $n$ mapped to infinity, so that Eq.~\eqref{eq:bfkl} becomes the LO BFKL (or Balitsky-Kovchegov, linearized) equation in the dipole form, with eigenvalue $\chi(\gamma)$ on $|x_i-x_j|^{2\gamma}$.

\subsection{Relating Detector Matching Coefficient to Wilson Line Matrix Element}
At leading power, soft radiation off the hard partons is described by Wilson lines along their directions, and the hadronic QQC factorizes as
\begin{align}
    \langle\cQ(n_1) \cQ(n_2)\rangle = \langle [\cQ_P(n_1) \cQ_P(n_2)]_R\rangle + \sum_{m\geq 2} \int \left[\prod_{k=3}^{m+2} d n_k \right]
    \langle 0|W_{m,\{n_k\}}^{\dagger\{\bar{a}_k\}}\cQ(n_1) \cQ(n_2) W_{m,\{n_k\}}^{\{a_k\}}|0\rangle
    H_{m,\{n_k\}}^{\{a_k\},\{\bar{a}_k\}} \,.
\end{align}
Here, $W_{m,\{n_k\}}^{\{a_k\}}$ is an $m$-Wilson line operator along direction $\{n_k\} = \{n_3,\dots, n_{m+2}\}$ and color indices $\{a_3, \dots a_{m+2}\}$. The explicit color indices are
\begin{align}
   W_{m,\{n_k\}}^{\dagger\{\bar{a}_k\}}\cdots W_{m,\{n_k\}}^{\{a_k\}} = \left[\left(W_{n_{m+2}}^\dagger\right)^{\bar{a}_{m+2} b_{m+2}}\dots\left(W_{n_3}^\dagger\right)^{\bar{a}_3 b_3}\right] \cdots \left[\left(W_{n_3}\right)^{b_3 a_3}\dots \left(W_{n_{m+2}}\right)^{b_{m+2} a_{m+2}}\right]\,.
\end{align}
The hard density matrix is
\begin{align}
    H_{m,\{n_k\}}^{\{a_k\},\{\bar{a}_k\}} = \int_0^\infty \prod_{k=3}^{m+2} \frac{E_k^{d-2} dE_k}{(2\pi)^{d-1}2E_k}
    (2\pi)^d \delta\left(q-\sum_{k=3}^{m+2} E_k n_k \right)
    \mathcal{M}_{m}^{\{a_k\}}(\{p_k=E_k n_k\})
    \mathcal{M}_{m}^{*\{\bar{a}_k\}}(\{p_k=E_k n_k\})\,.
\end{align}
At the first non-vanishing order in the Wilson-line expansion,
the matrix element can be decomposed, upon contraction with the hard
density matrix, into a sum of dipole contributions $\mathcal W_{ij}$,
as shown below.
\begin{equation}
\langle 0|
W_{m,\{n_k\}}^{\dagger\{\bar a_k\}}
\mathcal Q(n_1)\mathcal Q(n_2)
W_{m,\{n_k\}}^{\{a_k\}}
|0\rangle
\overset{H_m}{=}
\sum_{3\leq i<j\leq m+2}
(\mathcal W_{ij})_{\bar a_i\bar a_j,a_i a_j}
\prod_{k\geq 3,\,k\neq i,j}\delta_{\bar a_k a_k}\,.
\end{equation}
With this observation, we have a simplified structure
\begin{equation}
\begin{aligned}
&\sum_{m\geq 2}\int\!\left[\prod_{k=3}^{m+2}dn_k\right]
\langle 0|
W_{m,\{n_k\}}^{\dagger\{\bar a_k\}}
\mathcal Q(n_1)\mathcal Q(n_2)
W_{m,\{n_k\}}^{\{a_k\}}
|0\rangle
H_{m,\{n_k\}}^{\{a_k\},\{\bar a_k\}}
=\int dn_3\,dn_4\,
(\mathcal W_{34})_{\bar a_3\bar a_4,a_3 a_4}
\mathcal H_{2,\{n_3,n_4\}}^{a_3,\bar a_3;a_4,\bar a_4}\,,
\end{aligned}
\end{equation}
where $\mathcal H_{2,\{n_3,n_4\}}^{a_3,\bar a_3;a_4,\bar a_4}$ is
\begin{equation}
\begin{aligned}
&\mathcal H_{2,\{n_3,n_4\}}^{a_3,\bar a_3;a_4,\bar a_4}
=\int_0^\infty
\frac{E_3^{d-2}dE_3}{(2\pi)^{d-1}2E_3}
\frac{E_4^{d-2}dE_4}{(2\pi)^{d-1}2E_4}
\Bigg[\sum_{m\geq 2}\int\prod_{\ell=5}^{m+2}
\frac{d^{d-1}\vec p_\ell}{(2\pi)^{d-1}2E_\ell}
(2\pi)^d\delta\bigg(q-\sum_{k=3}^{m+2}E_kn_k\bigg)
\\
&\qquad\qquad
\mathcal M_m^{a_3,a_4,a_5,\ldots,a_{m+2}}
(E_3n_3,E_4n_4,p_5,\ldots,p_{m+2})
\mathcal M_m^{*\,\bar a_3,\bar a_4,a_5,\ldots,a_{m+2}}
(E_3n_3,E_4n_4,p_5,\ldots,p_{m+2})
\Bigg]\,.
\end{aligned}
\end{equation}

\textit{Color structure.---}
Expanding the $m$ Wilson lines to first non-vanishing order, we define
\[
G_{ij}=\frac{4\pi\alpha_s(\mu)}{N_c^2-1}
\int_0^\infty ds\,ds'\,
\langle 0|n_i\cdot A^c(sn_i)
\mathcal Q(n_1)\mathcal Q(n_2)
n_j\cdot A^c(s'n_j)|0\rangle\,.
\]
Using color conservation $\sum_i\mathbf T_i=0$
on the hard amplitude, we obtain
\begin{equation}
\sum_{i,j=3}^{m+2}\mathbf T_i\cdot\mathbf T_j\,G_{ij}
=\sum_{3\leq i<j\leq m+2}
\underbrace{-\mathbf T_i\cdot\mathbf T_j
(G_{ii}+G_{jj}-G_{ij}-G_{ji})}
_{\displaystyle\equiv\,\mathcal W_{ij}}\,.
\end{equation}
Identifying $S(n_1,n_2;n_3,n_4)
=C_F(G_{33}+G_{44}-G_{34}-G_{43})$
at this order, the final result at LL accuracy is

\begin{align}
     &\sum_{m\geq 2} \int \left[\prod_{k=3}^{m+2} d n_k \right]
    \langle 0|W_{m,\{n_k\}}^{\dagger\{\bar{a}_k\}}\cQ(n_1) \cQ(n_2) W_{m,\{n_k\}}^{\{a_k\}}|0\rangle
    H_{m,\{n_k\}}^{\{a_k\},\{\bar{a}_k\}} \nn\\
    = &-\frac{N_c}{N_c^2-1}\int dn_3 dn_4 S(n_1,n_2;n_3,n_4)
    \left[(T^c)_{\bar a_3a_3}(T^c)_{\bar a_4a_4}\,\mathcal{H}^{a_3,\bar a_3;a_4,\bar a_4}_{2,\{n_3,n_4\}}+(3\leftrightarrow 4)\right]+ \text{N$^{k\geq 1}$LL contributions}
\end{align}
where the combination in the square bracket is identified as $\langle\colon\!\cN^c(n_3)\cN^c(n_4)\colon\rangle$ and $S(n_1,n_2;n_3,n_4)$ is, explicitly,
\begin{align}
    &S(n_1,n_2;n_3,n_4) \nn\\
    =&  \frac{2\pi \alpha_s(\mu)}{N_c} \int_0^\infty ds ds^\prime 
    \langle 0| [n_3\cdot A^{c}(s n_3)-n_4\cdot A^{c}(s n_4)]\cQ(n_1) \cQ(n_2) [n_3\cdot A^{c}(s^\prime n_3)-n_4\cdot A^{c}(s^\prime n_4)]|0\rangle
     + o(\alpha_s(\mu))\,.
\end{align}
The leading term in the Wilson-line expansion is not manifestly gauge invariant by itself. A possible gauge-invariant, non-perturbative completion that reproduces this term is provided by the normalized fundamental dipole matrix element
\begin{align}
 S(n_1,n_2;n_3,n_4)\equiv \frac{1}{N_c}\operatorname{Tr}_c
 \langle0|\boldsymbol W_{34}^{\dagger}\cQ(n_1)\cQ(n_2)
 \boldsymbol W_{34}|0\rangle\,, \qquad
 \boldsymbol W_{34}\equiv W_{n_3}W_{n_4}^{\dagger}\,.
 \label{eq:S-dipole}
\end{align}
Therefore the two-Wilson-line matrix element reduces to the color-singlet dipole function, namely the charge-charge correlation of the QCD vacuum in the presence of a light-like Wilson-line cusp.

The above derivation holds at LL accuracy for
arbitrary $N_c$. Assuming that the dipole structure
persists in the non-perturbative regime, and using
the symmetry of $S$ under $n_3\leftrightarrow n_4$,
we obtain at leading power
\begin{align}\label{eq:soft-NN}
\langle\cQ(n_1) \cQ(n_2)\rangle = \langle [\cQ_P(n_1) \cQ_P(n_2)]_R\rangle - \frac{N_c}{N_c^2-1}\int dn_3dn_4\, S(n_1,n_2;n_3,n_4)\,\langle\colon\!\cN^c(n_3)\cN^c(n_4)\colon\rangle\,.
\end{align}
Thus the hard process enters only through the density of color dipoles on the celestial sphere, while the non-perturbative charge correlation is entirely contained in the universal dipole function~\eqref{eq:S-dipole}.

\paragraph*{Harmonic analysis.---}
The matrix element $S(n_1,n_2;n_3,n_4)$ depends on four null vectors on the celestial sphere, resembling a four-point function in conformal field theory. Since $W_{\lambda n}=W_n$ and $\cQ(\lambda n)=\lambda^{2-d}\cQ(n)$, it is Lorentz covariant with homogeneity $0$ in $n_3,n_4$ and $2-d$ in $n_1,n_2$. Following the idea of Ref.~\cite{Kologlu:2019mfz}, we apply the harmonic analysis to this matrix element. The celestial projection of $S$ on $(n_1,n_2)$ is a Lorentz-covariant function of $n$ (homogeneity $J_L$) and $n_3,n_4$ (homogeneity $0$), which is unique up to normalization:
\begin{align}\label{eq:sigma}
\cP^n_{J_L}\big[S(\cdot,\cdot;n_3,n_4)\big]=\sigma(J_L)\left[\frac{(2n\cdot n_3)(2n\cdot n_4)}{2n_3\cdot n_4}\right]^{\frac{J_L}{2}}\,.
\end{align}
Equivalently, $S$ admits the celestial partial wave expansion
\begin{align}
    S(n_1,n_2;n_3,n_4)
    = \int_{\Gamma_+} \frac{d J_L}{2\pi i}\,\frac{\sigma(J_L)}{n(J_L)}\,\Psi_{J_L}(n_1,n_2;n_3,n_4)\,,
\end{align}
where $\Psi_{J_L}$ is the celestial partial wave, i.e.\ the Lorentz-covariant eigenfunction of the Casimir operator acting on $(n_1,n_2)$ with the homogeneity of $S$, normalized such that $\cP^n_{J_L'}[\Psi_{J_L}(\cdot,\cdot;n_3,n_4)]=2\pi n(J_L)\delta(\nu-\nu')\big[\frac{(2n\cdot n_3)(2n\cdot n_4)}{2n_3\cdot n_4}\big]^{J_L/2}$. Averaged over the orientation of a back-to-back dipole, it reduces to the kernel of Eq.~\eqref{eq:kernel}, $\Psi_{J_L}\to\frac{\Gamma(1+J_L/2)^2}{16\pi^2\Gamma(J_L+2)}\cK_{J_L}(z_{12})$ in $d=4$.
Inserting Eq.~\eqref{eq:sigma} into Eq.~\eqref{eq:soft-NN} and using the definition~\eqref{eq:PL} for the integral over $n_3,n_4$ we find (in the following, the Wilson-line matrix element is understood to be renormalized consistently with Eqs.~\eqref{eq:BFKL-ren}and~\eqref{eq:QQC-ren})
\begin{align}
\cP^n_{J_L}\big[\langle\cQ(n_1) \cQ(n_2)\rangle\big]=\langle [\cD^{\mathrm{QQC}_P}_{J_L}]_R(n)\rangle-\frac{\sigma(J_L)}{2C_F}\,\frac{\Gamma\big(\frac{J_L+d-2}{2}\big)^2}{\Gamma(J_L+d-2)}\,\langle\cD^\BFKL_{J_L}(n)\rangle\,,
\end{align}
which is the matrix element of the factorization formula~\eqref{eq:factorization}, with
\begin{align}\label{eq:C-Wilson}
C(J_L)=-\frac{\sigma(J_L)}{2C_F}\,\frac{\Gamma\big(\frac{J_L+d-2}{2}\big)^2}{\Gamma(J_L+d-2)}\,.
\end{align}
The coefficient $\sigma(J_L)$ can be computed in any frame. Averaging Eq.~\eqref{eq:sigma} over the orientation of a back-to-back dipole, $n_3=(1,\vec{m})$, $n_4=(1,-\vec{m})$, and using Eq.~\eqref{eq:DQQC-spectrum}, we obtain in $d=4$
\begin{align}\label{eq:C-frame}
C(J_L)=-\frac{8\pi^2}{C_F}\int_0^1 dz\, w(z)\cK_{J_L}(z)\,\bar S(z)\,,\qquad
\bar S(z_{12})=\int\frac{d^2m}{4\pi}\,S\big(n_1,n_2;(1,\vec m),(1,-\vec m)\big)\,,
\end{align}
i.e.\ $C(J_L)$ is, up to normalization, the celestial spectrum of the charge-charge correlation of a back-to-back Wilson-line dipole. Since the hard process only enters through $\langle\colon\!\cN^c\cN^c\colon\rangle$, we expect $C(J_L)$ to be the same for any hard process with final-state dipoles. %

\end{document}